\documentclass[twocolumn]{aastex631}

\usepackage{amsmath}
\usepackage{booktabs}
\usepackage{graphicx}

\newcommand{\Nqueue}{6{,}667}
\newcommand{\NqueueSE}{2{,}405}
\newcommand{\NqueueSF}{4{,}262}
\newcommand{\Ncontrols}{3}

\newcommand{\Ncontnan}{69}
\newcommand{\Nfail}{10}
\newcommand{\Nproc}{6{,}657}
\newcommand{\Nsdelow}{6{,}464}
\newcommand{\Ngridedge}{148}
\newcommand{\Npulsator}{6}
\newcommand{\Nstageeb}{4}
\newcommand{\Nper}{35}
\newcommand{\Nst}{19}
\newcommand{\Ncand}{54}
\newcommand{\Ncandstars}{53}
\newcommand{\Npc}{1}
\newcommand{\Nfa}{28}
\newcommand{\Neb}{4}
\newcommand{\Nneb}{2}
\newcommand{\Ntiertwo}{7}
\newcommand{\Ngapedge}{11}
\newcommand{\Nnoise}{5}
\newcommand{\Nasteroid}{2}
\newcommand{\Nbackground}{1}

\newcommand{\Nprefix}{2{,}800}
\newcommand{\Npostfix}{3{,}867}
\newcommand{\Ngapprefix}{11}

\newcommand{\NperInj}{1{,}292}
\newcommand{\NperStars}{323}
\newcommand{\NperHarm}{3}
\newcommand{\NperSnrOk}{758}
\newcommand{\NstInj}{645}
\newcommand{\NstStars}{323}
\newcommand{\NstPre}{26}
\newcommand{\NstClean}{619}
\newcommand{\NstGapRemoved}{14}

\newcommand{\NperLost}{52}
\newcommand{\NperLostGrid}{35}
\newcommand{\NperLostEb}{16}
\newcommand{\NperLostGap}{1}
\newcommand{\NperFewMissed}{64}
\newcommand{\NperFewSde}{42}
\newcommand{\NstEraPre}{270}
\newcommand{\NstEraPreGap}{14}
\newcommand{\NstEraPost}{349}
\newcommand{\NstEraPostGap}{0}
\newcommand{\NstLost}{193}
\newcommand{\NstLostSes}{151}
\newcommand{\PerDetK}{597}
\newcommand{\PerDetN}{1292}
\newcommand{\PerDetPct}{46.2}
\newcommand{\PerDetLo}{44.8}
\newcommand{\PerDetHi}{47.6}
\newcommand{\PerVetK}{545}
\newcommand{\PerVetN}{1292}
\newcommand{\PerVetPct}{42.2}
\newcommand{\PerVetLo}{40.8}
\newcommand{\PerVetHi}{43.6}
\newcommand{\PerSnrK}{533}
\newcommand{\PerSnrN}{1292}
\newcommand{\PerSnrPct}{41.3}
\newcommand{\PerSnrLo}{39.9}
\newcommand{\PerSnrHi}{42.6}

\newcommand{\PerHiVetPct}{70.3}

\newcommand{\PerSmallK}{17}
\newcommand{\PerSmallN}{468}
\newcommand{\PerSmallPct}{3.6}

\newcommand{\PerSubNepK}{150}
\newcommand{\PerSubNepN}{319}
\newcommand{\PerSubNepPct}{47.0}

\newcommand{\PerTwoK}{12}
\newcommand{\PerTwoN}{59}
\newcommand{\PerTwoPct}{20.3}

\newcommand{\PerThreeK}{31}
\newcommand{\PerThreeN}{48}
\newcommand{\PerThreePct}{64.6}

\newcommand{\PerFewPct}{40.2}

\newcommand{\PerMidK}{63}
\newcommand{\PerMidN}{69}
\newcommand{\PerMidPct}{91.3}

\newcommand{\PerManyK}{326}
\newcommand{\PerManyN}{333}
\newcommand{\PerManyPct}{97.9}

\newcommand{\PerGiantK}{34}
\newcommand{\PerGiantN}{63}

\newcommand{\StDetK}{374}
\newcommand{\StDetN}{619}
\newcommand{\StDetPct}{60.4}
\newcommand{\StDetLo}{58.4}
\newcommand{\StDetHi}{62.4}
\newcommand{\StVetK}{181}
\newcommand{\StVetN}{619}
\newcommand{\StVetPct}{29.2}
\newcommand{\StVetLo}{27.4}
\newcommand{\StVetHi}{31.1}
\newcommand{\StFinK}{167}
\newcommand{\StFinN}{619}
\newcommand{\StFinPct}{27.0}
\newcommand{\StFinLo}{25.2}
\newcommand{\StFinHi}{28.8}

\newcommand{\StAllVetPct}{28.2}

\newcommand{\StAllFinPct}{25.9}

\newcommand{\StSubNepK}{35}
\newcommand{\StSubNepN}{288}
\newcommand{\StSubNepPct}{12.2}

\newcommand{\StBigK}{127}
\newcommand{\StBigN}{229}
\newcommand{\StBigPct}{55.5}

\newcommand{\tic}{TIC~65575657}
\newcommand{\nb}{TIC~65575661}

\shorttitle{TESS S85--86 M/K-Dwarf Search and TIC~65575657}
\shortauthors{Karademir}

\begin{document}

\title{An Open-Source Transit Search of 6,667 M and K Dwarfs in TESS Sectors 85--86 and the Sub-Neptune Candidate TIC~65575657}

\author[0009-0009-1407-9980]{Cemre Metin Karademir}
\affiliation{Department of Electrical and Electronics Engineering, Hacettepe University, Ankara, T\"{u}rkiye}
\email{karademircemremetin@gmail.com}

\begin{abstract}
We searched 200-s TESS-SPOC light curves of \Nqueue{} M and K dwarfs ($T_{\rm eff} \le 5200$~K, $R_\star \le 0.80\,R_\odot$, $T \le 13.5$) from Sectors 85 and 86 with an open-source pipeline; \Nproc{} were processed. A Box Least Squares search with analytic vetoes and a single-event detector produced \Nper{} periodic and \Nst{} single-transit crossings on \Ncandstars{} stars. Scripted rules (including a combined ${\rm SNR} \ge 7.1$) and three manual overrides classify them as \Nfa{} false alarms, \Neb{} eclipsing binaries, \Nneb{} nearby eclipsing binaries, \Ngapedge{} gap-edge events, \Nnoise{} noise events, \Nasteroid{} asteroid crossings (one confirmed in pixel data), \Nbackground{} background artifact, and \Npc{} planet candidate. With all sectors included, two of the \Nfa{} false alarms exceed 7.1: one is a nearby eclipsing binary and one (${\rm SNR} = 8.9$) is unresolved. Injections on \NperStars{} stars show that \PerSnrPct\% of \NperInj{} periodic signals pass the search, the vetoes, and an injected-depth stand-in for the SNR cut, and \StFinPct\% of \NstClean{} single transits pass detection, vetoes, and the gap-edge rule. Multi-day data gaps lower the BLS recovery of strong signals with only two or three transits to \PerFewPct\%. The candidate, \tic{}, is a $T = 10.69$ K dwarf at 102~pc with six transits in Sectors 18 and 86: $P = 5.1878696 \pm 0.0000096$~d, depth $2141^{+109}_{-101}$~ppm, and $R_p = 3.67^{+0.41}_{-0.39}\,R_\oplus$. Pixel-response-function fits to difference images prefer the target over the $10.7''$ neighbor \nb{} by a nominal $\Delta\chi^2 = 18.6$. \texttt{TRICERATOPS} gives ${\rm FPP} = 0.028 \pm 0.003$ and ${\rm NFPP} = 0.0088 \pm 0.0006$; both exceed the validation limits, so the signal remains a candidate. Validation needs ground photometry of \nb{} and a contrast curve. The signal had been publicly listed in 2026 October (eumemic 2026; Molina 2026); our detection is an independent blind recovery.
\end{abstract}

\keywords{Exoplanet detection methods (489) --- Transit photometry (1709) --- M dwarf stars (982) --- K dwarf stars (876) --- Open source software (1866)}

\section{Introduction}
\label{sec:intro}

The Transiting Exoplanet Survey Satellite \citep[TESS;][]{Ricker2015} records full-frame images (FFIs) at 200-s cadence in its second extended mission. High-level FFI light curves from TESS-SPOC \citep{Caldwell2020} and the Quick-Look Pipeline \citep[QLP;][]{Huang2020} make it possible to search stars that were never on the 2-min target list. Cool dwarfs are a good place to look: a sub-Neptune produces a transit of a few parts per thousand, and many such stars have only one or two sectors of FFI data, so a weak signal in a new sector can be missed before multi-sector data accumulate.

A survey of this kind is only useful if its detection efficiency is measured and its false positives are accounted for. We describe a small, fully scripted search of \Nqueue{} M and K dwarfs in Sectors 85 and 86, run on free continuous-integration (CI) runners with our open-source pipeline \citep{Karademir2026}. Dispositions come from scripted rules, with three manual overrides that we document, and the injection--recovery tests run inside the same code as the search. We also report the problems found during the run, including a parameter that was changed partway through it.

Section~\ref{sec:sample} defines the sample and the pipeline. Section~\ref{sec:results} gives the disposition of every threshold crossing, the injection--recovery completeness, and the failure modes we found. Section~\ref{sec:tic65575657} reports the vetting and modeling of the one remaining candidate, \tic{}. Section~\ref{sec:discussion} lists what is needed to classify it.

\section{Sample and Pipeline}
\label{sec:sample}

\subsection{Sector 85--86 M/K Dwarf Sample}
\label{sec:queue}

We listed all TESS-SPOC 200-s light curves \citep{Caldwell2020} in Sectors 85 and 86 and matched them to TIC v8.2 \citep{Stassun2019}. Four cuts define the sample:
\begin{enumerate}
    \item $T_{\rm eff} \le 5200$~K;
    \item $R_\star \le 0.80\,R_\odot$, which also removes giants;
    \item $T \le 13.5$;
    \item TIC contamination ratio $\le 0.25$ (the \Ncontnan{} stars with no contamination ratio were kept).
\end{enumerate}
Stars listed in the ExoFOP TOI or CTOI tables or in the TESS eclipsing-binary catalog \citep{Prsa2022} when the queue was built were removed, except for a random 2\% retained as blind controls (\Ncontrols{} stars). For a star observed in both sectors we used the Sector~86 light curve. The frozen queue holds \Nqueue{} stars, \NqueueSE{} from Sector~85 and \NqueueSF{} from Sector~86. A total of \Nfail{} light curves could not be downloaded from MAST within the 25-s timeout, so \Nproc{} stars were searched.

\subsection{Stage 1: Search on CI Runners}
\label{sec:worker}

The queue was processed in six GitHub Actions runs between 2026 December 9 and 11. Each job reads \texttt{PDCSAP\_FLUX}, drops cadences with any bit of the \texttt{lightkurve} ``hard'' quality bitmask, and normalizes the light curve. Flares are masked with \texttt{AltaiPony} \citep{Ilin2021} with $N_1 = N_2 = 4$ and $N_3$ equal to 10~min of consecutive cadences (3 cadences at 200~s). If more than 10\% of the cadences would be masked, which happens for pulsators, flare masking is skipped and only $3.5\sigma$ upward outliers are clipped.

\paragraph{Periodic search.} A 0.75-d time-windowed Tukey biweight filter \citep[\texttt{wotan};][]{Hippke2019} flattens the light curve for a Box Least Squares search \citep[BLS;][]{Kovacs2002} over 5000 log-uniform periods from 0.5~d to the smaller of 11~d and 1/2.2 of the baseline, and 16 log-spaced durations from 0.48 to 6~h, with each period searching only durations below 10\% of the period. A threshold crossing requires ${\rm SDE} \ge 7.0$. Peaks at the edge of the period or duration grid are vetoed. The light curve is then re-flattened with the candidate transits masked ($\pm 1.5$ durations) and a window of $\max(0.75~{\rm d}, 6 \times {\rm duration})$, and the vetoes are applied. A pulsation test fits sinusoids at $P/2$, $P$, $2P$, and at the Lomb--Scargle period when $P$ is a near-integer multiple of it, and vetoes the signal if the out-of-transit amplitude has ${\rm SNR} \ge 10$ and is at least 30\% of the depth. Eclipsing-binary vetoes reject fewer than two observed transits, an odd--even depth difference above $3\sigma$, $R_p > 22\,R_\oplus$, and a secondary eclipse at phase 0.5 deeper than half the primary depth and $3\sigma$. Three false-alarm tests based on LEO-Vetter \citep{Kunimoto2025} reject signals with at least half of the transits within two durations of a $\ge 0.3$-d gap, a single dominant transit (depth-to-median ratio $> 1.5$ with the other transits consistent with zero), or a transit-shape metric ${\rm SHP} > 0.6$.

\paragraph{Single-transit search.} To reach periods beyond $\sim 13$~d, where a sector contains one transit, the flare-masked light curve is flattened with a wider biweight window ($\ge 1$~d, three times the longest trial duration). For each cadence and each trial duration (1.5, 2.5, 4, 6, 8, and 10~h, truncated at 1.2 times the duration of a central transit on a 730-d circular orbit around the star), the box depth is measured against a local baseline 0.75--4 durations away. The single-event statistic (SES) divides the depth by 1.4826 times the median absolute deviation of all box depths at that duration, so it includes red noise on that timescale. Boxes centered within 0.5~d of a sector edge or of a gap longer than ${\rm GAP\_DAYS}$, or overlapping a momentum dump (with a 1-h margin), are excluded before the peak is chosen. An event must have ${\rm SES} \ge 8$, exceed the strongest upward event found by the same search on the inverted light curve, have a depth of at least 500~ppm, and imply $R_p \le 22\,R_\oplus$. Its shape is then tested: no hole longer than 0.05~d inside the box, ${\rm SES} \ge 8$ after dropping the two deepest cadences, and agreement within $3\sigma$ between the two halves of the box and between the baselines before and after it. Finally, the \texttt{SAP\_FLUX} depth must be at least half the \texttt{PDCSAP\_FLUX} depth, the \texttt{SAP\_BKG} residual inside the box must stay below $4\sigma$ after a quadratic fit to the local baseline, and fewer than four events in the sector may reach 65\% of its SES. The search costs $\mathcal{O}(N \log N)$ per trial duration. ${\rm GAP\_DAYS}$ was 0.3~d for the first \Nprefix{} queue positions (including failed downloads) and 0.15~d for the remaining \Npostfix{} (Section~\ref{sec:failures}).

\paragraph{Flux-level injection--recovery (FLTI).} Stars with ${\rm TIC~ID} \bmod 20 = 0$ receive injected transits computed with \texttt{batman} \citep{Kreidberg2015}, multiplied into \texttt{PDCSAP\_FLUX} (and \texttt{SAP\_FLUX}) after quality masking and before flare masking and detrending. Each such light curve is then passed through the same search code. Four periodic injections per star draw $P$ log-uniformly in 0.5--11~d, $R_p/R_\star$ log-uniformly in 0.01--0.20, and $b$ uniformly in 0--1, with $a/R_\star$ from the TIC density and at least two transits in the data. A periodic injection is detected if the BLS peak has ${\rm SDE} \ge 7$, a period within 1\% of the injected one, and an epoch within half a transit duration. Two single-transit injections per star draw $P$ log-uniformly in 30--300~d, depth log-uniformly in 800--10{,}000~ppm, and $b$ uniformly in 0--0.8, keeping draws with $T_{14}$ in 1.5--10~h and at least half of the transit in the data; one is detected if the recovered event time lies within $\max(T_{14}/2, 1~{\rm h})$ of the injected one. Both logs record whether the injection also passed all Stage-1 vetoes. Of the 329 processed stars with ${\rm TIC~ID} \bmod 20 = 0$, \NperStars{} (4.9\% of the \Nproc{}) received injections; the other six were processed near the end of the longest run, after the time reserved for injections had run out.

\subsection{Stage 2: Disposition Rules}
\label{sec:vetter}

The disposition of each crossing is set by \texttt{scripts/disposition\_v4.py}. The Tier-1 SNR threshold was chosen before the table was produced; the single-event thresholds reuse the constants of the detector. The rules and the table were committed together, so apart from the SNR threshold we cannot document that the rules predate the table.

\paragraph{Periodic crossings.}
\begin{enumerate}
    \item \textbf{Tier 1.} A narrow BLS is run around $P$, $P/2$, and $2P$ on the combined light curve of up to eight sectors of the star, spread evenly in time. If the star has SPOC 2-min light curves, only those sectors are combined; otherwise its TESS-SPOC FFI sectors are used. The SNR is the BLS depth over its uncertainty. Crossings with ${\rm SNR} < 7.1$ \citep{Jenkins2002} are false alarms (FA). Because this rule can leave out the 200-s sector in which a crossing was found, we repeated Tier~1 for every false alarm with all of its SPOC and TESS-SPOC sectors. Two crossings then exceed ${\rm SNR} = 7.1$, and we examined both in \texttt{TESSCut} difference images. TIC~430327885 (0.5510~d, ${\rm SNR} = 12.7$) is contaminated by the contact binary CSS\_J015428.5+402613, $51''$ away: the BLS period is 3/2 of its VSX period (0.367302~d) to within 0.01\%, and Gaussian-PSF fits prefer the binary over the target by $\Delta\chi^2 = 27$ in Sector~58 and 19 in Sector~85. TIC~20766993 (1.5590~d, ${\rm SNR} = 8.9$) is unresolved. Its depths agree between Sector~18 ($485 \pm 103$~ppm) and Sector~85 ($561 \pm 120$~ppm), and 300 searches of the same data at unrelated periods, with the in-transit cadences removed, reach at most ${\rm SNR} = 8.1$. The difference images do not locate the source: the target fits best in Sector~85, but at only $2.7\sigma$, and Sector~18 gives no usable position. We keep it as an FA in Table~\ref{tab:disposition} because the table follows the rule as it was run, but we cannot exclude that it is a real transit signal.
    \item \textbf{Tier 2.} The rest receive a vetting dossier: ExoFOP TOI/CTOI, TESS EB and VSX matches within $150''$ and Gaia DR3 non-single-star solutions within $21''$; LEO-Vetter flux tests \citep{Kunimoto2025}; per-sector depth consistency and leave-one-sector-out SNR; Gaia DR3 neighbors \citep{GaiaDR3}; and a difference-image centroid from target pixel files. A LEO-Vetter secondary-eclipse or odd--even failure gives EB; a significant centroid offset gives NEB; a single-sector signal or any other rejection gives a systematic or false positive; otherwise the crossing stays a planet candidate (PC).
\end{enumerate}

\paragraph{Single-transit crossings.} Each event is checked in its own sector with the \texttt{lightkurve} default quality mask, and the first matching rule wins: (1) gap\_edge, if the event center lies within ${\rm EDGE\_DAYS} = 0.5$~d of the sector edges or of the edges of any gap longer than ${\rm GAP\_MIN\_DAYS} = 0.1$~d; (2) asteroid, if a $>5\sigma$ flux bump and a $>5\sigma$ \texttt{MOM\_CENTR} excursion occur within 0.5~d outside the event; (3) background, if the \texttt{SAP\_BKG} excess in the event is at least the flux deficit; (4) noise, if ${\rm SES} < 8$ or the strongest inverted event or a second event in the sector reaches 70\% of the SES; (5) NEB, if the in-event centroid shift exceeds $5\sigma$; otherwise PC.

Three dispositions are manual overrides recorded in the script: \tic{} (Section~\ref{sec:tic65575657}), the single-transit event on TIC~21099038 (Section~\ref{sec:failures}), and TIC~236757688 (Section~\ref{sec:disposition}).

\section{Results}
\label{sec:results}

\subsection{Disposition of All Threshold Crossings}
\label{sec:disposition}

Of the \Nproc{} searched stars, \Nsdelow{} had ${\rm SDE} < 7$, \Ngridedge{} were vetoed at the BLS grid edge, \Npulsator{} as pulsators, and \Nstageeb{} as eclipsing binaries by the Stage-1 vetoes; \Nper{} periodic crossings remained. The single-transit search kept \Nst{} events. TIC~121507569 appears in both lists, so the \Ncand{} crossings come from \Ncandstars{} stars. Table~\ref{tab:disposition} lists them by disposition.

\begin{deluxetable*}{llcp{9.5cm}}
\tablewidth{0pt}
\tablecaption{Disposition of the \Ncand{} Stage-1 Crossings (\Ncandstars{} Stars) \label{tab:disposition}}
\tablehead{
\colhead{Channel} & \colhead{Disposition} & \colhead{$N$} & \colhead{TIC IDs and notes}
}
\startdata
Periodic & PC & \Npc{} & 65575657 (manual audit, Section~\ref{sec:tic65575657}; combined ${\rm SNR} = 22.6$) \\
Periodic & FA (combined ${\rm SNR} < 7.1$) & \Nfa{} & combined SNR 4.7--6.6 under the fixed rule; e.g.\ 431961538, 63562126, 240961648. Two exceed 7.1 with all sectors (see note) \\
Periodic & EB & \Neb{} & 121507569, 219817506, 422613125 (significant secondary); 233010801 (odd--even) \\
Periodic & NEB & \Nneb{} & 229707225 (difference-image centroid $25.3''$ from the target, $5.5\sigma$); 236757688 (manual; eclipses on TYC~4433-413-1, $43.9''$ away) \\
\hline
Single & gap\_edge & \Ngapedge{} & S86 cluster at BTJD 3649.52--3649.60: 9751781, 66320112, 117493669, 237206654, 260363478, 468391482; S85: 34716062, 467359170 (BTJD 3629.72--3629.73), 196282575, 240815479 (3623.20--3623.58); S86: 219102076 (3655.79) \\
Single & noise & \Nnoise{} & 73522057, 116369968, 121507569, 284086869, 470924804 (inverted or second event $\ge 70\%$ of the SES) \\
Single & asteroid & \Nasteroid{} & 21099038 (manual; moving source in \texttt{TESSCut} background pixels); 284177933 (automatic: flux bump $191\sigma$, centroid excursion $28\sigma$) \\
Single & background & \Nbackground{} & 85634575 (\texttt{SAP\_BKG} excess 13{,}179~ppm vs.\ 3{,}134~ppm dip) \\
\enddata
\tablecomments{Generated from \texttt{data/disposition\_v4.csv}. No single-transit event was left as PC or NEB. TIC~121507569 is counted in both channels. The \Nfa{} FA labels follow the fixed Tier-1 rule, which uses only the SPOC 2-min sectors of a star that has them; with all sectors included, two of them exceed ${\rm SNR} = 7.1$: TIC~430327885 (12.7, a nearby eclipsing binary) and TIC~20766993 (8.9, unresolved; Section~\ref{sec:vetter}).}
\end{deluxetable*}

Tier~1 removed \Nfa{} of the \Nper{} periodic crossings; their combined SNR under the fixed rule ranged from 4.7 to 6.6 (two exceed 7.1 when all sectors are used; Section~\ref{sec:vetter}). Only \Ntiertwo{} stars reached Tier~2. Four of them are eclipsing binaries. None of the four has a match in the ExoFOP TOI/CTOI or TESS EB tables within $150''$ or among Gaia DR3 non-single-star solutions within $21''$, and no VSX entry within $150''$ has a period harmonically related to theirs. TIC~236757688 was first labeled an eclipsing binary from its odd--even depth difference, but the source is the known eclipsing binary TYC~4433-413-1, $43.9''$ away: its VSX period (4.437542~d) is twice the BLS period, and in \texttt{TESSCut} pixels of Sectors~85 and 86 the eclipses are 16--18\% deep on that star and below 0.5\% on the target. The original dossier query missed this entry because one VizieR mirror returned incomplete results; we corrected the query and repeated it for all Tier-2 stars. TIC~229707225 has a VSX rotational-variable entry but no eclipsing-binary entry; its difference-image centroid points to a neighbor. Without the manual audit, \tic{} would have stayed a PC with two review flags: two Gaia neighbors within $21''$ that the dossier could not exclude, and no SPOC target pixel file for the centroid test. The audit of Section~\ref{sec:tic65575657} examined both: difference-image PRF fits disfavor the $20.5''$ neighbor strongly and prefer the target over the $10.7''$ neighbor \nb{}, but they do not conclusively exclude \nb{}, which needs ground photometry.

None of the \Ncontrols{} blind controls (TIC~259168516, 233629963, 389900760) produced a periodic or single-transit crossing (all three had ${\rm SDE} < 7$ and ${\rm SES} < 8$). We did not check how strong their known signals are in these sectors, so this is not a measure of sensitivity; Section~\ref{sec:completeness} uses injections for that.

\subsection{Injection--Recovery Completeness}
\label{sec:completeness}

\begin{figure*}[t]
    \centering
    \includegraphics[width=\textwidth]{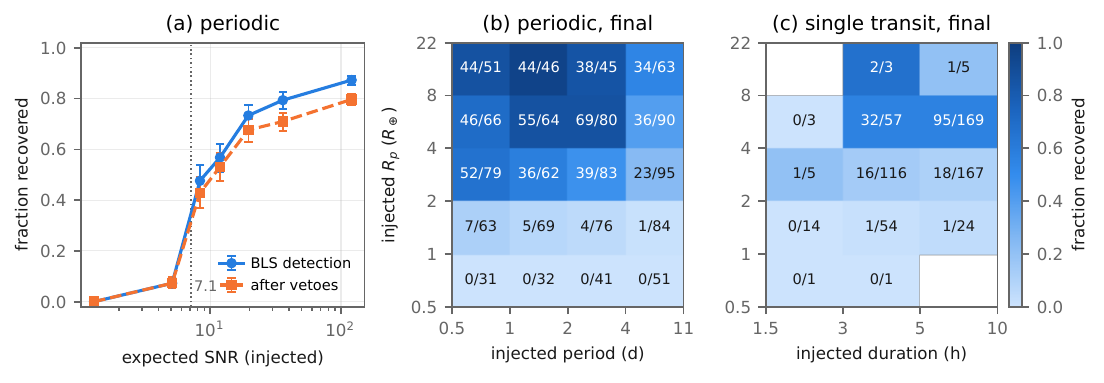}
    \caption{Injection--recovery results for the Sector 85--86 search. (a) Fraction of periodic injections recovered by BLS (circles) and after the Stage-1 vetoes (squares) as a function of the expected SNR of the injection; the dotted line marks 7.1. (b) Periodic injections passing the vetoes with expected ${\rm SNR} \ge 7.1$, by injected period and planet radius; each cell gives recovered/injected. (c) Single-transit injections (\NstClean{}, excluding the pre-fix batch) passing detection, the Stage-1 vetoes, and the gap\_edge rule, by injected duration and planet radius. Empty cells contain no injections.}
    \label{fig:flti}
\end{figure*}

Figure~\ref{fig:flti} and Table~\ref{tab:flti} summarize the FLTI results. All numbers come from \texttt{scripts/completeness\_v4.py}; intervals are 68\% Wilson binomial intervals.

\textit{Periodic.} The \NperInj{} injections on \NperStars{} stars were recovered by BLS in \PerDetPct\% of cases and survived the Stage-1 vetoes in \PerVetPct\% (another \NperHarm{} injections were found only at a harmonic of the injected period and are counted as missed). The injection log does not store the multi-sector BLS SNR that Tier~1 uses, so we approximate Tier~1 by requiring the expected SNR of the injection, $\delta_{\rm inj}\,\sqrt{n_{\rm in}}/\sigma$ with $\sigma$ the per-cadence scatter after the first flattening and $n_{\rm in}$ the number of in-transit cadences, to be $\ge 7.1$. This is an approximation. The expected SNR uses the injected depth rather than the depth that survives detrending, which makes it optimistic; adding sectors at Tier~1 raises the SNR of a real signal, which works the other way; we have not measured which effect dominates. With this proxy, \PerSnrPct\% (\PerSnrK/\PerSnrN) of all periodic injections reach a PC-eligible state. Among the \NperSnrOk{} injections with expected ${\rm SNR} \ge 7.1$, \PerHiVetPct\% pass the Stage-1 search and vetoes. For $2 \le R_p < 4\,R_\oplus$ and $0.5 \le P \le 11$~d the rate is \PerSubNepPct\% (\PerSubNepK/\PerSubNepN); below $2\,R_\oplus$ it is \PerSmallPct\% (\PerSmallK/\PerSmallN), so the search is not sensitive to Earth-sized planets around most of these stars. Of the \PerDetK{} detected injections, \NperLost{} were lost to Stage-1 vetoes: \NperLostGrid{} at the BLS grid edge, \NperLostEb{} to the eclipsing-binary tests, and \NperLostGap{} to the gap test.

\textit{Few transits and data gaps.} The search loses strong signals when only two or three transits are observed. Among injections with expected ${\rm SNR} \ge 25$, BLS recovers \PerTwoPct\% (\PerTwoK/\PerTwoN) of those with two transits, \PerThreePct\% (\PerThreeK/\PerThreeN) with three, \PerMidPct\% (\PerMidK/\PerMidN) with four or five, and \PerManyPct\% (\PerManyK/\PerManyN) with six or more. This is why only \PerGiantK{} of \PerGiantN{} injected planets with $8 \le R_p < 22\,R_\oplus$ and $4 \le P \le 11$~d are recovered (Figure~\ref{fig:flti}b). Of the \NperFewMissed{} missed signals with two or three transits, \NperFewSde{} have the highest BLS peak within 1\% of the injected period but ${\rm SDE} < 7$: the signal is found and then rejected by the threshold. The main cause is the time sampling of these sectors (Section~\ref{sec:failures}). \tic{} lies at this limit: it was detected from three transits in Sector~86 with ${\rm SDE} = 7.05$, so similar signals in the sample can easily have been missed.

\textit{Single transit.} Of the \NstInj{} logged single-transit injections (\NstStars{} stars; one star has a single entry), \NstPre{} come from the first 300-star batch, which ran before the injection code also modified \texttt{SAP\_FLUX}. In that batch 9 of the 18 detected injections failed the SAP-consistency veto for that reason alone, so we exclude it and use the remaining \NstClean{}. Of these, \StDetPct\% are detected and \StVetPct\% pass all Stage-1 vetoes. Applying the same gap\_edge rule as Section~\ref{sec:vetter} (${\rm EDGE\_DAYS} = 0.5$~d, ${\rm GAP\_MIN\_DAYS} = 0.1$~d) at the recovered event time removes \NstGapRemoved{} more, leaving \StFinPct\% (\StFinK/\StFinN). With all \NstInj{} injections the corresponding rates are \StAllVetPct\% before and \StAllFinPct\% after the rule. For $2 \le R_p < 4\,R_\oplus$ the final single-transit rate is only \StSubNepPct\% (\StSubNepK/\StSubNepN), against \StBigPct\% (\StBigK/\StBigN) for $4 \le R_p < 8\,R_\oplus$. Most of the losses are injections found at the right time but with ${\rm SES} < 8$ (\NstLostSes{} of the \NstLost{} detected but vetoed); the single-transit channel is therefore mainly sensitive to planets larger than Neptune.

\begin{deluxetable}{lcc}
\tablecaption{FLTI Recovery by Stage \label{tab:flti}}
\tablehead{
\colhead{Stage} & \colhead{$k/n$} & \colhead{Fraction (\%)}
}
\startdata
\multicolumn{3}{c}{\textit{Periodic (\NperStars{} stars)}} \\
BLS detection & \PerDetK/\PerDetN & \PerDetPct{} [\PerDetLo, \PerDetHi] \\
+ Stage-1 vetoes & \PerVetK/\PerVetN & \PerVetPct{} [\PerVetLo, \PerVetHi] \\
+ expected ${\rm SNR} \ge 7.1$ & \PerSnrK/\PerSnrN & \PerSnrPct{} [\PerSnrLo, \PerSnrHi] \\
\hline
\multicolumn{3}{c}{\textit{Single transit (excluding pre-fix batch)}} \\
Detection & \StDetK/\StDetN & \StDetPct{} [\StDetLo, \StDetHi] \\
+ Stage-1 vetoes & \StVetK/\StVetN & \StVetPct{} [\StVetLo, \StVetHi] \\
+ gap\_edge rule & \StFinK/\StFinN & \StFinPct{} [\StFinLo, \StFinHi] \\
\enddata
\tablecomments{Brackets give 68\% Wilson intervals. The rates average over the injection priors of Section~\ref{sec:worker} and over the \NperStars{} stars with ${\rm TIC~ID} \bmod 20 = 0$; they are not a completeness for a fixed planet population.}
\end{deluxetable}

These numbers have four further limits. (1) They describe \NperStars{} stars chosen by TIC~ID, not each of the \Nqueue{} stars, and they average over the injection priors. (2) The periodic Tier-1 cut is approximated as described above. (3) Tier~2 (LEO-Vetter tests, catalog checks, and the difference-image centroid) was not run on injections, so the rate at which it rejects real planets is not measured; at Tier~2 we rejected \Neb{} EBs and \Nneb{} NEBs and kept \Npc{} PC. (4) Of the automated single-transit rules, only gap\_edge was applied to injections; the asteroid, background, and noise rules need light-curve segments or a second-event SES that the injection log does not store.

\subsection{Failure Modes and Method Notes}
\label{sec:failures}

\paragraph{Multi-day gaps and the SDE threshold.} After quality masking, the light curves of these sectors have long gaps. In eight stars checked per sector, the longest gap is 3.2--5.0~d in Sector~85 and 3.6--8.6~d in Sector~86. We tested their effect with box signals of fixed ${\rm SNR} = 60$ and two or three observed transits ($4 \le P \le 11$~d) in white noise, searched with the Stage-1 BLS (\texttt{scripts/sde\_gap\_test.py}). On the time stamps of eight Sector~83 stars, whose longest gap is 0.2~d, 79 of 80 signals are recovered. When the gaps of eight Sector~86 stars are imposed on the same time stamps, 31 of 80 are recovered; on the real Sector~86 time stamps, 49 of 80. The loss is largest for two transits (23 of 24 recovered without the gaps, 5 of 45 with them). The recovered period stays correct in 77 of 80 cases in both gapped sets. With long gaps, more trial periods fit the few observed transits partially, which raises the scatter of the BLS spectrum relative to its peak (from 0.09 to 0.14 for two transits) and lowers the SDE at constant SNR. The fixed threshold ${\rm SDE} \ge 7$ is therefore stricter in these sectors than in sectors without long gaps. We did not lower it after the search; a threshold calibrated on the sampling of each light curve could recover part of this loss.

\paragraph{Gap edges and the GAP\_DAYS change.} The Sector 85 and 86 light curves also contain downlink gaps of about 0.21~d. The first version of the single-transit detector treated only gaps longer than 0.3~d as gaps, so events next to the 0.21-d gaps were not excluded. We lowered ${\rm GAP\_DAYS}$ to 0.15~d after the first \Nprefix{} queue positions had been processed and did not reprocess them. All \Ngapprefix{} gap\_edge events in Table~\ref{tab:disposition} come from those \Nprefix{} stars and none from the later \Npostfix{}. The gap\_edge rule at Stage~2 removed them, but the two parts of the sample were searched with different exclusion zones. The injections show the same split: the gap\_edge rule removes \NstEraPreGap{} of the \NstEraPre{} clean single-transit injections from the first \Nprefix{} stars and \NstEraPostGap{} of the \NstEraPost{} from the rest. The detector and the Stage-2 rule still use different gap definitions (0.15~d with the hard quality mask versus 0.1~d with the default mask), but on the later stars the rule removed no injected transit.

\paragraph{Clustered events in time.} Six of the gap\_edge events, on six different stars in Sector~86, fall between BTJD 3649.52 and 3649.60, and two Sector~85 events fall at BTJD 3629.72--3629.73. A transit on one star cannot be coincident with transits on several unrelated stars, so events that share a time across stars are instrumental. Our rules test each star alone and catch these only because they lie near gaps. A future version should flag any event whose time coincides, within its duration, with events on several other stars in the same sector (and ideally the same camera and CCD) before per-star vetting.

\paragraph{An asteroid missed by the light-curve rules.} The automated rules left the Sector~85 event on TIC~21099038 (BTJD 3619.11, 1.5~h, $\approx 6700$~ppm, ${\rm SES} = 10.2$) as a PC: it is not near a gap, its centroid shift is $0.7\sigma$, and the one-dimensional background rule, which fits a quadratic trend to \texttt{SAP\_BKG}, could not model the knee of a scattered-light ramp at the event. In an $11 \times 11$-pixel \texttt{TESSCut} \citep{Brasseur2019} cutout, a point source crosses the background pixels at about $1.8$~px~h$^{-1}$ ($\approx 38''$~h$^{-1}$) during the event, 3.6~pixels from the target at mid-event. Because the background estimate rises while the target's pixels do not change, the background-subtracted flux drops. The other asteroid event, TIC~284177933, was classified by the automated rule (a flux bump with a centroid excursion next to the event); we have not inspected it in \texttt{TESSCut}, so its nature is not confirmed at pixel level. A pixel-level moving-object check would be needed to catch objects that cross only the background pixels.

\paragraph{One sector per star.} Stage~1 searches one sector per star, so a one-sector systematic can pass all Stage-1 vetoes. Tier~1, which combines up to eight sectors of the star (only the SPOC 2-min sectors where they exist; Section~\ref{sec:vetter}), removed \Nfa{} of the \Nper{} periodic crossings. \tic{} itself crossed the Stage-1 threshold with three transits and ${\rm SDE} = 7.05$ in Sector~86, just above the limit of 7.0.

\section{The Sub-Neptune Candidate TIC~65575657}
\label{sec:tic65575657}

\subsection{Host Star and Catalog Checks}
\label{sec:host}

\tic{} (TYC~2874-745-1, Gaia DR3~238386907024652672; $\alpha = 03^{\rm h}39^{\rm m}16\fs16$, $\delta = +43^\circ49'57\farcs6$ at epoch J2016.0) is a K dwarf with Gaia DR3 parallax $9.825 \pm 0.023$~mas ($d = 101.8 \pm 0.2$~pc), $V = 11.48$, $G = 11.31$, $T = 10.69$, and $K = 9.20$. TIC v8.2 \citep{Stassun2019} gives $T_{\rm eff} = 4753 \pm 103$~K, $\log g = 4.53 \pm 0.09$, $R_\star = 0.783 \pm 0.057\,R_\odot$, $M_\star = 0.764 \pm 0.088\,M_\odot$, and a contamination ratio of 0.028. The SPOC \texttt{CROWDSAP} is 0.963 in Sector~18 and 0.956 in Sector~86. The Gaia DR3 renormalized unit weight error is ${\rm RUWE} = 1.25$, below the usual 1.4 limit for binarity but slightly elevated.

On 2026 December~9 the ExoFOP-TESS page for the star listed no TOI, no CTOI, and no imaging, spectroscopy, or time-series notes. The full TOI (8183 rows) and CTOI (5139 rows) tables have no entry within $180''$ (nearest TOI $49.6'$, nearest CTOI $50.9'$) and no period match at $P/3$, $P/2$, $P$, $2P$, or $3P$ (within 0.1\%) within $1^\circ$. VSX lists the star as a Gaia DR3 rotational variable ($G = 11.29$--11.34, no period) and has no eclipsing binary or other variable within $21''$. On 2026 December~11, a $30''$ SIMBAD query returned only the star itself with no references, and a $20''$ VizieR query returned no match in the TESS EB catalog \citep{Prsa2022}, Planet Hunters TESS, or the Gaia DR3 eclipsing binaries.

The signal had, however, been made public before our search found it.
\begin{itemize}
    \item The independent multi-sector TESS search of \citet{eumemic2026} listed \tic{} on 2026 October~9 (commit \texttt{f3da7ec}) at $P = 5.187878$~d (depth 1910~ppm). It was placed in their class of candidates with a neighbor within $15''$, together with a weaker 10.866-d signal on the same star. We have not tested that second signal.
    \item The same repository's list of later reports credits \citet{Molina2026}, a Zenodo software release of 2026 October~25, with also reporting the 5.188-d signal.
\end{itemize}
Neither listing appears in the ExoFOP TOI or CTOI tables or as an ExoFOP observing note, so the checks above did not find them; we found them on 2026 December~15. Our detection is an independent blind recovery of a previously listed candidate, not a new discovery. The vetting, modeling, and pixel-level tests below are our own. Our period agrees with that of \citet{eumemic2026} within $0.4\sigma$.

\subsection{Transits and Light-Curve Model}
\label{sec:mcmc}

TESS observed the star in Sector~18 (30-min FFI cadence) and Sector~86 (200~s). Seven transits fall in usable TESS-SPOC data. An eighth epoch (E1, BTJD~3654.056) falls in a Sector~86 data gap; QLP has data there but with a background 3.9 times the normal level, so that epoch is uninformative. Sector~18 epoch E$-358$ (BTJD~1791.614) lies 5.3~h from a data gap, has a \texttt{MOM\_CENTR} excursion of $(-10.6, -13.2)$~mpix, about 25 times that of the other transits, a SAP SNR of only 0.7, and no in-transit QLP data. We exclude it and model six transits: Sector~18 epochs E$-357$, E$-355$, E$-354$ and Sector~86 epochs E$-1$, E0, E2. All six are also seen in the QLP light curves. The box depths agree between sectors ($2033 \pm 183$~ppm in Sector~18 and $1900 \pm 143$~ppm in Sector~86; $z = -0.57$). If E$-358$ is kept, the Sector~18 difference image prefers the $10.7''$ neighbor ($\Delta\chi^2 = 19.5$); a blend on the neighbor would affect every transit rather than one next to a gap, which is why we exclude it and report six transits rather than seven.

\begin{figure*}[tp]
    \centering
    \includegraphics[width=0.92\textwidth]{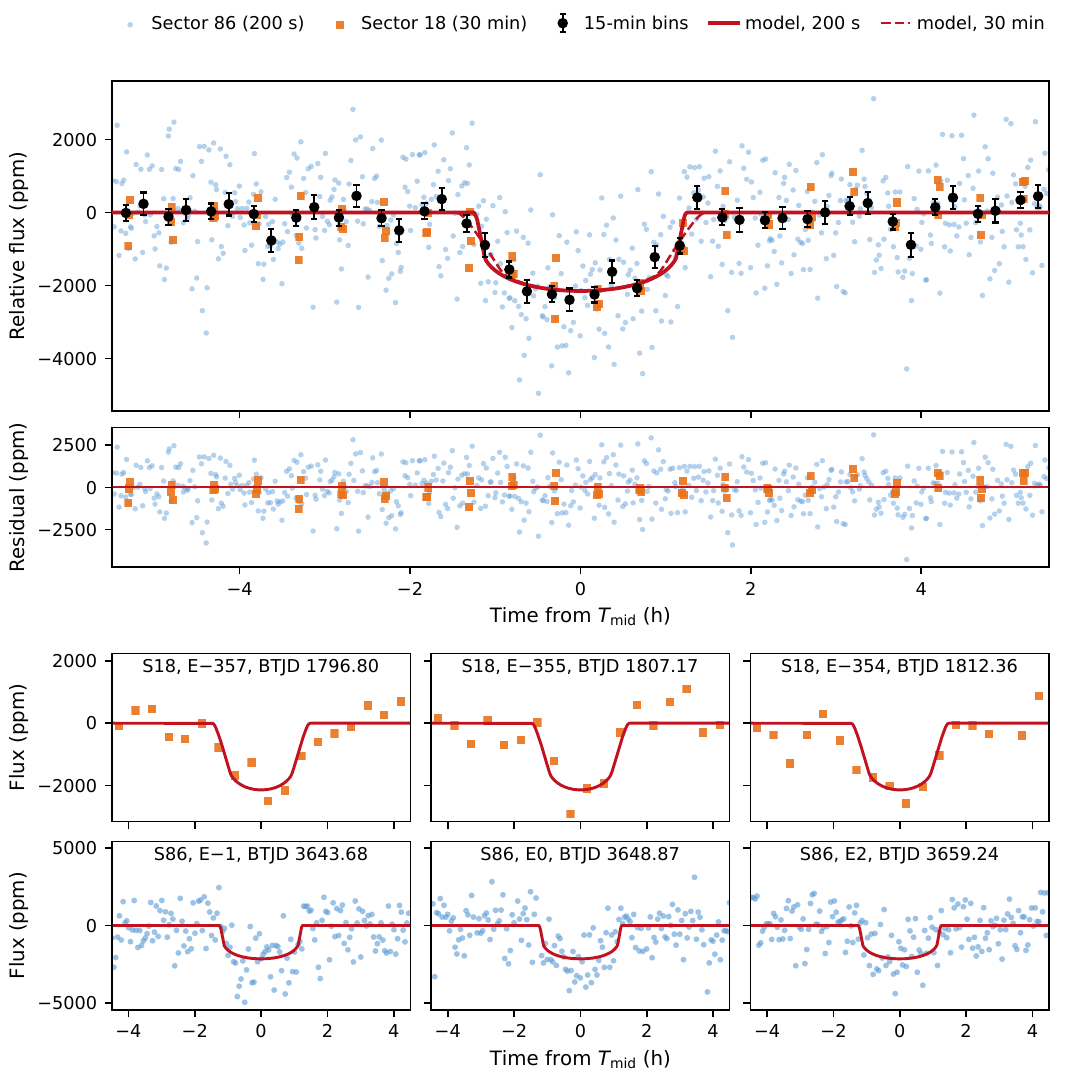}
    \caption{TESS-SPOC \texttt{PDCSAP\_FLUX} of \tic{} for the six transits used in the fit: Sector~18 (orange squares, 30-min cadence; E$-358$ excluded) and Sector~86 (blue circles, 200~s). \textit{Top:} phase-folded light curve with 15-min inverse-variance-weighted bins (black) and the MCMC model for 200-s (solid red) and supersampled 30-min (dashed red) data. \textit{Middle:} residuals. \textit{Bottom:} the six individual transits, labeled by sector and epoch, with the joint model.}
    \label{fig:lc}
\end{figure*}

We flattened \texttt{PDCSAP\_FLUX} with a 0.8-d biweight filter with the transits masked and fit a circular \texttt{batman} model \citep{Kreidberg2015} with \texttt{emcee} \citep{ForemanMackey2013}: 32 walkers, 6000 steps, 2000 burn-in, acceptance fraction 0.42. Free parameters were $T_0$, $P$, $R_p/R_\star$, $b$, $a/R_\star$, and a jitter term. Sector~18 was supersampled 11 times over the 30-min cadence, the quadratic limb-darkening coefficients were fixed at (0.4757, 0.1731), the TESS-band values of \citet{Claret2017} for $T_{\rm eff} = 4750$~K, $\log g = 4.5$, and solar metallicity, and a Gaussian prior $\rho_\star = 1.59 \pm 0.50\,\rho_\odot$ was placed on the stellar density, from the TIC mass and radius with 10\% uncertainties each; we use 10\% rather than the TIC values to allow for systematic errors in model-based stellar radii and masses. \texttt{PDCSAP\_FLUX} already includes the \texttt{CROWDSAP} correction, so no further dilution was applied. Figure~\ref{fig:lc} shows the fit and Table~\ref{tab:params} lists the parameters. The planet radius uses $R_\star = 0.783 \pm 0.078\,R_\odot$, i.e.\ a 10\% uncertainty rather than the TIC value. Compared with the seven-transit LEO-Vetter solution, $P$ shifts by $+8.9 \times 10^{-6}$~d ($0.9\sigma$) and $T_0$ by $+0.4$~min. The small $T_{14}$ uncertainty depends on the density prior; with $b$ unconstrained, $T_{14} = 2.65 \pm 0.72$~h.

\begin{deluxetable*}{lll}
\tablewidth{0pt}
\tablecaption{Stellar and Transit Parameters of \tic{} \label{tab:params}}
\tablehead{
\colhead{Parameter} & \colhead{Value} & \colhead{Source / Note}
}
\startdata
\multicolumn{3}{c}{\textit{Host star}} \\
$T_{\rm eff}$ (K) & $4753 \pm 103$ & TIC v8.2 \\
$R_\star$ ($R_\odot$) & $0.783 \pm 0.057$ & TIC v8.2 ($\pm 0.078$ used for $R_p$) \\
$M_\star$ ($M_\odot$) & $0.764 \pm 0.088$ & TIC v8.2 \\
Distance (pc) & $101.8 \pm 0.2$ & Gaia DR3 parallax \\
Gaia DR3 RUWE & 1.25 & \\
SPOC \texttt{CROWDSAP} & 0.963 (S18), 0.956 (S86) & applied in \texttt{PDCSAP\_FLUX} \\
\hline
\multicolumn{3}{c}{\textit{Transit model (six transits, MCMC)}} \\
$P$ (d) & $5.1878696 \pm 0.0000096$ & \\
$T_0$ (${\rm BJD}_{\rm TDB}$) & $2460648.86799 \pm 0.00126$ & BTJD 3648.86799 \\
Depth at mid-transit (ppm) & $2141^{+109}_{-101}$ & $(R_p/R_\star)^2 = 1836$~ppm \\
$T_{14}$ (h) & $2.49 \pm 0.07$ & $2.65 \pm 0.72$ without $\rho_\star$ prior \\
$R_p/R_\star$ & $0.0429^{+0.0017}_{-0.0013}$ & \\
$b$ & $0.43^{+0.18}_{-0.23}$ & $b \ge 0.95$ disfavored \\
$a/R_\star$ & $15.2^{+1.1}_{-1.7}$ & \\
$R_p$ ($R_\oplus$) & $3.67^{+0.41}_{-0.39}$ & \\
$T_{\rm eq}$ (K) & $862^{+52}_{-36}$ & $A_B = 0$, full redistribution \\
MES & 16.3 & LEO-Vetter \\
\hline
\multicolumn{3}{c}{\textit{Vetting}} \\
Odd--even depth difference & $0.90\sigma$ & \\
Secondary at phase 0.677 & $63 \pm 145$~ppm & two flagged artifacts removed \\
\texttt{TRICERATOPS} FPP & $0.028 \pm 0.003$ & 5 runs, no contrast curve \\
\texttt{TRICERATOPS} NFPP & $0.0088 \pm 0.0006$ & NEB on \nb{}: 0.0083 \\
\enddata
\end{deluxetable*}

Odd and even depths agree within $0.90\sigma$, and there is no dip at $P/2$. The stellar-density prior costs only $\Delta\chi^2 = 0.03$ relative to a fit without it, so the transit duration is consistent with a circular orbit around \tic{}. LEO-Vetter flagged a possible secondary eclipse at phase 0.677 (\texttt{sig\_sec} = 4.23). The pooled signal comes from two cadence groups with quality flags: Sector~18 epoch $-355$ next to a gap (\texttt{QUALITY} = 512) and Sector~86 epoch 2 in the last 2~h of the sector (\texttt{QUALITY} = 128). Without them the combined secondary depth is $63 \pm 145$~ppm ($0.4\sigma$; QLP $-48 \pm 208$~ppm), and a persistent 600-ppm secondary is excluded by Sector~18 alone at $4.6\sigma$. We find no evidence for an eccentric eclipsing binary. The Gaia rotational signal (Lomb--Scargle period $\approx 7.7$~d, 4--7~ppt) varies far more slowly than the 2.5-h transit. It is, however, close to $3P/2 = 7.78$~d (ratio 1.48), so the spot pattern returns to nearly the same phase every three orbits. Starspots do not produce a 2.5-h dip, but residuals of the detrending may repeat between transits instead of averaging out.

\subsection{Source Location}
\label{sec:centroid}

Only two Gaia DR3 neighbors are bright enough to produce the 2.1-ppt signal: \nb{} at $10.7''$ ($G = 16.08$, $\varpi = 1.854 \pm 0.047$~mas, $\approx 540$~pc; its parallax differs from the target's by $152\sigma$) and Gaia DR3~238386907024652544 at $20.5''$ ($G = 17.04$, $\varpi = 0.088 \pm 0.076$~mas; $123\sigma$). Neither is bound to the target. Every other neighbor within $80''$ would need an eclipse deeper than 100\%.

We tested the source position on the six transits in two ways. First, the in-minus-out SPOC flux-weighted centroids (\texttt{MOM\_CENTR1/2}), with uncertainties from the same statistic at 355--471 random epochs, are $(-0.39 \pm 0.20, -0.28 \pm 0.16)$~mpix in Sector~86 and $(+0.10 \pm 0.28, -0.10 \pm 0.26)$~mpix in Sector~18. Second, we fit $15 \times 15$-pixel \texttt{TESSCut} difference images with a scene model in which the transit occurs on the target or on one neighbor, first with a Gaussian PSF and then with the camera- and CCD-specific TESS pixel response function (PRF; \texttt{TESS\_PRF} v0.1.3; Sector~18 camera~1 CCD~1, Sector~86 camera~1 CCD~2). The out-of-transit PRF scene fits leave residual rms-to-peak ratios of 0.026 (Sector~18) and 0.024 (Sector~86) with pointing offsets below 0.06~px. Table~\ref{tab:prf} gives the results.

\begin{deluxetable*}{lcc}
\tablewidth{0pt}
\tablecaption{Difference-Image Source Tests for \tic{} \label{tab:prf}}
\tablehead{
\colhead{Quantity} & \colhead{Gaussian PSF} & \colhead{TESS PRF}
}
\startdata
$\Delta\chi^2$, target vs.\ \nb{}, S18 & 8.6 & 10.0 \\
$\Delta\chi^2$, target vs.\ \nb{}, S86 & 13.3 & 8.6 \\
$\Delta\chi^2$, target vs.\ \nb{}, total & 21.9 & 18.6 (nominal) \\
$\Delta\chi^2$, target vs.\ $20.5''$ neighbor & $\ge 44$ per sector & 110 ($43.4 + 66.8$) \\
Free centroid, S86: offset from target & $4.4''$ ($1.8\sigma$) & $4.3''$ ($2.0\sigma$) \\
Free centroid, S86: separation from \nb{} & $2.8\sigma$ & $3.4\sigma$ \\
Free centroid, S18: offset from target & --- & $3.0''$ ($0.6\sigma$) \\
Free centroid, S18: separation from \nb{} & --- & $1.5\sigma$ \\
$\chi^2_{\rm min}/{\rm dof}$ (S18, S86) & 0.44, 0.79 & 0.42, 0.77 \\
Eclipse depth required on \nb{} & $\sim 16\%$ & 12.7--12.8\% \\
\enddata
\end{deluxetable*}

With the PRF, the target is preferred over \nb{} by a nominal $\Delta\chi^2 = 18.6$ and over the $20.5''$ neighbor by 110. We do not convert these values to a confidence level: the noise in neighboring pixels is correlated, $\chi^2_{\rm min}/{\rm dof}$ differs from 1 in both sectors, and we did not calibrate the statistic with injected signals. In Sector~18 the two tests differ in strength: $\Delta\chi^2 = 10.0$ disfavors \nb{}, but the free centroid is only $1.5\sigma$ from it. The first number compares two fixed positions using per-pixel errors; the second fits a free two-dimensional position whose uncertainty comes from bootstrapping the transits, of which Sector~18 has three at 30-min cadence. The Sector~18 centroid alone does not exclude \nb{}. A bright comparison star in the same frames shows no dip. The result depends on the epochs used: adding the gap epoch S86~E1 lowers the Sector~86 $\Delta\chi^2$ from 8.6 to 2.4, because its difference image is dominated by systematics (peak $15.6$ vs.\ $5.1~e^-\,{\rm s}^{-1}$ without it). \texttt{TESS\_Localize} \citep[v0.7.6;][]{Higgins2023} did not help: five configurations placed the source $11''$--$32''$ from the target in different directions with formal errors of $\sim 1''$, because a 2-ppt, six-transit box signal spread over many harmonics leaves most harmonic amplitudes below $2\sigma$. The pixel data favor the target but do not settle the question; ground photometry of \nb{} remains the deciding test.

\subsection{Statistical Validation}
\label{sec:triceratops}

We ran \texttt{TRICERATOPS} \citep[v1.1.0;][]{Giacalone2021} on the six-transit phase fold ($\pm 0.25$~d, 10-min bins, 72 points, $\sigma \approx 387$~ppm) with the SPOC apertures of both sectors (12 and 14 pixels), a depth of 2141~ppm, and no contrast curve. Five runs give ${\rm FPP} = 0.028 \pm 0.003$ and ${\rm NFPP} = 0.0088 \pm 0.0006$. In a representative run the scenario probabilities are 0.818 (TP), 0.141 (PTP), 0.021 (STP), 0.009 (DTP), 0.0083 (NEB on \nb{}), and 0.0010 (BEB); all others are below $10^{-3}$.

\citet{Giacalone2021} require ${\rm FPP} < 0.015$ and ${\rm NFPP} < 10^{-3}$ for validation, and ${\rm FPP} < 0.5$ and ${\rm NFPP} < 10^{-3}$ for a likely planet; ${\rm NFPP} > 0.1$ marks a likely nearby false positive. With ${\rm NFPP} = 0.0088$, \tic{} is in neither class: it is unclassified, and we treat it as a planet candidate, not a confirmed or validated planet. The NEB scenario on \nb{} contributes 0.0083 of the NFPP ($0.0083/0.0088 \approx 94\%$). \texttt{TRICERATOPS} does not use the centroid results of Section~\ref{sec:centroid}, so this NFPP is an upper limit in that sense. Excluding an eclipse on \nb{} would leave ${\rm NFPP} \approx 0.0005$. The FPP is dominated by the STP scenario (a planet around an unresolved companion), which only a high-resolution contrast curve can constrain.

\section{Discussion and Follow-Up}
\label{sec:discussion}

If the signal is confirmed on \tic{}, the companion is a sub-Neptune ($R_p = 3.67^{+0.41}_{-0.39}\,R_\oplus$, $P = 5.19$~d, $T_{\rm eq} = 862^{+52}_{-36}$~K for zero albedo, about 790~K for a Bond albedo of 0.3) around a $K = 9.20$ star at 102~pc. With the revised boundaries of \citet{CastroGonzalez2024}, it lies outside the Neptunian desert \citep{Mazeh2016}, which ends at $P \approx 3$~d. Its period is in the range of their Neptunian ridge (3.2--5.7~d), but that overdensity was identified for planets of 5.5--8.5~$R_\oplus$, larger than this candidate. The star is bright enough for radial-velocity work, but the 4--7~ppt spot modulation implies activity noise, and a rotation period near $3P/2$ would make it harder to separate from the planetary signal.

Two observations would settle its status. (1) Seeing-limited photometry of \nb{} during a transit. If \nb{} were the source it would show a 13--16\% eclipse, so a 0.3--0.5-m telescope with seeing $\le 3''$, no heavy defocus (which merges the $10.7''$ pair), and coverage of ingress or egress plus about 1~h of baseline is sufficient. The six-transit ephemeris predicts mid-transit times to about 3~min through 2027 March. From the T\"UB\.ITAK National Observatory (Antalya), the window of 2027 January~26, 16:21--18:50~UTC, covers the full transit; two more windows, on 2027 January~31 and February~26, cover ingress. (2) A speckle or adaptive-optics contrast curve to test the slightly elevated RUWE and lower the STP share of the FPP below the validation limit.

Three weaknesses of the search were found only after it was run: an SDE threshold that rejects strong signals with two or three transits when a sector has multi-day gaps, a gap definition that did not match the 0.21-d downlink gaps, and a background rule that could not see an asteroid crossing only the background pixels. The last two were handled at the disposition stage; the first remains in the results and is measured by the injections. The completeness measurements cover the search and Stage-1 vetoes; the Tier-2 vetting that turned \Ntiertwo{} crossings into \Npc{} candidate is not covered by them.

\section*{Data Availability}

The pipeline, queue, scan logs, injection logs, disposition table, and the scripts that produce Table~\ref{tab:disposition}, Table~\ref{tab:flti}, and Figures~\ref{fig:flti} and \ref{fig:lc} are available at \url{https://github.com/CemreMetin/tess-planet-hunter}. The version archived on Zenodo as v4.0.0 \citep{Karademir2026}, DOI: \href{https://doi.org/10.5281/zenodo.25093580}{10.5281/zenodo.25093580}, predates the gap test of Section~\ref{sec:failures} and the script for Figure~\ref{fig:lc}. The archived v4.0.0 disposition table still lists TIC~236757688 as an eclipsing binary; the GitHub version has the corrected label. The audit of \tic{} and its detrended six-transit light curve are in \texttt{docs/results/}; the one-off scripts used for the MCMC fit, the PRF fits, and \texttt{TRICERATOPS} are not part of the repository. A vetting summary was posted to the ExoFOP-TESS page of \tic{} under the tag \texttt{20261210\_karademir\_vetting\_1}.

\section*{Acknowledgments}

This paper includes data collected by the TESS mission, funded by the NASA Science Mission Directorate, and accessed via the Mikulski Archive for Space Telescopes (MAST) at STScI. This work has made use of data from the European Space Agency (ESA) mission Gaia, the ExoFOP-TESS service operated by Caltech/IPAC, and the SIMBAD and VizieR databases (via the Harvard-Smithsonian CfA and IDIA mirrors). Large language models were used to assist with software development, candidate vetting and analysis, searches for prior reports, drafting, and text editing. Core search functions and parts of the vetting code are covered by automated unit tests, and the Stage-1 search and vetoes were tested with injection--recovery; the vetting stage was not run on injections. The survey counts and completeness results were generated by scripts, with the manual dispositions identified in the text. The author takes full responsibility for the results and text.

\software{Astropy \citep{Astropy2022}, AltaiPony \citep{Ilin2021}, batman \citep{Kreidberg2015}, emcee \citep{ForemanMackey2013}, LEO-Vetter \citep{Kunimoto2025}, Lightkurve \citep{Lightkurve2018}, TESSCut \citep{Brasseur2019}, TESS\_Localize \citep{Higgins2023}, TESS\_PRF, TESS Planet Hunter \citep{Karademir2026}, TRICERATOPS \citep{Giacalone2021}, wotan \citep{Hippke2019}.}

\bibliography{references}{}
\bibliographystyle{aasjournal}

\end{document}